\documentclass[%
 twocolumn,
 superscriptaddress,
 amsmath,amssymb,
 aps, prl,
]{revtex4-2}

\usepackage{graphicx}
\usepackage{dcolumn}
\usepackage{bm}
\usepackage{xcolor}
\usepackage[colorlinks=true, citecolor=blue, linkcolor=blue, urlcolor=blue]{hyperref}
\usepackage{bm}
\usepackage{comment}
\usepackage{CJKutf8}
\usepackage{mathrsfs}

\newcommand{\be}{\begin{equation}}
\newcommand{\ee}{\end{equation}}
\newcommand{\bw}{\begin{widetext}}
\newcommand{\ew}{\end{widetext}}
\newcommand{\ba}{\begin{aligned}}
\newcommand{\ea}{\end{aligned}}
\newcommand{\bes}{\begin{equation*}}
\newcommand{\ees}{\end{equation*}}
\newcommand{\bea}{\begin{eqnarray}}
\newcommand{\eea}{\end{eqnarray}}
\newcommand{\dd}{\text{d}}

\newcommand{\beq}{\begin{equation}}
\newcommand{\eeq}{\end{equation}}
\newcommand{\exclude}[1]{}

\definecolor{Orange}{rgb}{1.0,0.5,0.15}
\definecolor{Blue}{rgb}{0,0.08,0.65}
\definecolor{Red}{rgb}{0.65,0.08,0.05}
\definecolor{Green}{rgb}{0.15,0.45,0.25}
\definecolor{Pink}{rgb}{1.0,0.05,0.5}
\definecolor{bubbles}{rgb}{0.91, 1.0, 1.0}
\definecolor{aquamarine}{rgb}{0.5, 1.0, 0.83}
\definecolor{bubblegum}{rgb}{0.99, 0.76, 0.8}
\definecolor{bluebell}{rgb}{0.74, 0.74, 0.92}
\definecolor{dollarbill}{rgb}{0.72, 0.93, 0.6}
\definecolor{cred}{RGB}{238,28,37}

\usepackage{soul}
\usepackage{xcolor}

\newcounter{SGcounter}

\newcounter{LVWcounter}

\begin{document}

\preprint{APS/123-QED}

\title{\textbf{Analytic Matter Power Spectrum Inference} 
}%

\newcommand{\ubc}{Department of Physics and Astronomy, University of British Columbia, 6224 Agricultural Road, Vancouver, BC V6T 1Z1, Canada}

\newcommand{\nrc}{National Research Council Herzberg Astronomy and Astrophysics Research Centre, 5071 West Saanich Road, Victoria, B.C., V8Z 6M7, Canada}

\newcommand{\tdli}{Tsung-Dao Lee Institute, Shanghai Jiao Tong University, Shanghai 201210, China}

\newcommand{\doasjtu}{State Key Laboratory of Dark Matter Physics, School of Physics and Astronomy, Shanghai Jiao Tong University, Shanghai 200240, China}

\newcommand{\uvic}{Department of Physics and Astronomy, University of Victoria, Victoria, BC V8P 5C2, Canada}

\newcommand{\nagoya}{Graduate School of Science, Nagoya University, Furocho, Chikusa-ku, Nagoya, Aichi, 464-8602, Japan}

\newcommand{\cea}{Universit\'e Paris-Saclay, IPHT, DRF-INP, UMR 3681, CEA, Orme des Merisiers Bat 774, 91191 Gif-sur-Yvette, France}

\newcommand{\ubccs}{Department of Computer Science, University of British Columbia, 2366 Main Mall, Vancouver, BC V6T 1Z4, Canada}

\newcommand{\kmi}{Kobayashi-Maskawa Institute for the Origin of Particles and the Universe (KMI), Nagoya University, Nagoya, 464-8602, Japan}

\author{Shiming Gu (\begin{CJK}{UTF8}{gkai}{顾时铭}\end{CJK})}
\email{Contact author: shiming.gu@sjtu.edu.cn}
\affiliation{\tdli}
\affiliation{\doasjtu}
\affiliation{\nrc}
\affiliation{\uvic}
\affiliation{\ubc}

\author{Ziang Yan (\begin{CJK}{UTF8}{gkai}{颜子昂}\end{CJK})}
\affiliation{\nagoya}
\affiliation{\kmi}

\author{Ludovic Van Waerbeke}%
\affiliation{\ubc}




\date{\today}

\begin{abstract}
We present an analytic method for inferring the three-dimensional matter power spectrum from tomographic cosmic-shear measurements. At fixed projection geometry, growth history, and covariance, the conditional Gaussian likelihood is quadratic in the band-power amplitudes, allowing a closed-form, regularised reconstruction without iterative posterior sampling. The projection operator takes only a few minutes to construct, while each reconstruction, including measurement-covariance propagation, takes less than a second. 
In noiseless amplitude tests, the absolute fractional residuals of the central reconstructions remain below $2.5\%$ for $0.04<k<1.7~\mathrm{Mpc}^{-1}$. In KiDS-Legacy, the inferred large-scale power depends strongly on the covariance prescription. Within the validated range, neither reconstruction shows a sustained increase in suppression towards higher $k$ relative to the adopted dark-matter-only reference. The method provides a rapid way to identify which physical scales are most sensitive to analysis choices.
\end{abstract}

\maketitle


The matter distribution on cosmological scales provides an important probe of the standard cosmological model \cite{2002PhR...367....1B}. Its statistical properties are commonly characterised by the three-dimensional matter power spectrum, $P(k,z)$, which quantifies the variance of matter density fluctuations as a function of spatial scale, specified by the wavenumber $k$, and cosmic epoch, specified by the redshift $z$. 
The matter power spectrum has been measured using a variety of cosmological probes, including the cosmic microwave background \citep[e.g.,][]{Bridle03CMBReconstruction,Leach06CMBReconstruction}, the Lyman-$\alpha$ forest \citep[e.g.,][]{Viel04LyaReconstruction}, and galaxy clustering \citep[e.g.,][]{Peacock91GCReconstruction,Feldman94GCReconstruction}. However, these probes either primarily constrain the matter distribution in the early Universe or rely on uncertain bias prescriptions that can be difficult to model accurately.

Weak gravitational lensing probes the late-time non-linear matter distribution without requiring a galaxy-bias prescription. However, the line-of-sight projection mixes contributions from different physical scales $k$ and redshifts $z$ into the observed angular multipoles $\ell$, complicating the reconstruction of the underlying matter power spectrum. Early studies demonstrated that $P(k,z)$ could be reconstructed algebraically from weak-lensing measurements \cite{Pen03Reconstruction,Simon12Reconstruction}. In particular, \citet{Simon12Reconstruction} developed minimum-variance estimators for band-power deviations relative to a fiducial spectrum, together with a Bayesian formulation. However, the ill-conditioned nature of the projection can strongly amplify measurement noise, leading to oscillatory or unphysical reconstructions. In a follow-up work, \citet{Simon25Reconstruction}, stabilised the inference with a smoothness prior in addition to Hamiltonian Monte Carlo posterior sampling. Other subsequent approaches have also sought to mitigate these difficulties through sampling-based inference \cite{Gu23HMF,Preston24Reconstruction,Ye25Reconstruction,PerezSarmiento25Reconstruction,Broxterman25Reconstruction,Doux26Reconstruction}. The repeated sampling-based inference remains computationally expensive when assessing the impact of different covariance prescriptions, scale selections, and modelling assumptions in cosmological analysis pipelines. 
 
Nevertheless, the severe ill-conditioning of the inverse problem does not necessarily preclude the accurate recovery of smooth spectral variations. In the linear and quasi-linear regime, the spatial clustering and the temporal evolution of structure can be approximated as separable, allowing the matter power spectrum to be factorised into a fixed shape at a reference epoch (e.g., the present day) and a redshift-dependent growth factor. More generally, scale-dependent nonlinear evolution can be incorporated into the projection operator through a fixed reference spectrum, while preserving linearity in the unknown band amplitudes. This separation provides a basis for addressing the mixing of spatial modes induced by the line-of-sight projection of the lensing signal, thereby enabling a direct reconstruction of the underlying matter power spectrum.

In this letter, we demonstrate that smooth $k$ space variations of the matter power spectrum can be accurately reconstructed from tomographic cosmic-shear measurements despite the severe ill-conditioning of the underlying inverse problem. Initially motivated by the direct inversion method of \citet[][]{Simon12Reconstruction}, our algebraic method reconstructs independently adjustable band-power amplitudes at fixed cosmological geometry and growth history, without imposing a parametric spectral shape or requiring iterative posterior sampling. Once the projection operator has been constructed, the reconstruction is computationally inexpensive: constructing the operator takes approximately 5 CPU minutes, while each subsequent reconstruction, including
covariance propagation, takes only about 0.5 CPU seconds \footnote{
Wall-clock times measured on author's MacBook Pro with an Apple
M5 Pro chip.}. We validate the method using mock data vectors generated for different cosmological parameters and apply the method to KiDS-Legacy measurements \cite{Wright24KiDSDR5,Wright25KiDSLegacy}. We demonstrate the ability of this method to recover changes in the power-spectrum amplitude and assess its sensitivity to the assumed projection geometry, non-linear matter power-spectrum modelling, and intrinsic alignments. We then show that the method can efficiently investigate the covariance-dependent effects identified in our previous sampling-based analysis \cite{Gu26BNT3}. Its computational efficiency and analytic formulation also make it a valuable diagnostic tool for evaluating analysis pipelines in forthcoming weak-lensing surveys.

\paragraph*{Methodology} We first illustrate the construction of the projection operator under the assumption of scale-independent linear growth. We subsequently generalise this construction to accommodate non-linear evolution. Define the bin indicator:
\be
T_i(k)\equiv\mathbf 1_{[k_i,k_{i+1})}(k),
\label{eq:Tdef}
\ee
where $T_i(k)=1$ for $k\in [k_i,k_{i+1})$ and zero otherwise, and write the assumed spectrum as
\be
P_{\rm bin}(k,z)=D_+^2(z)\sum_{i=1}^{n_k}p_iT_i(k),
\label{eq:Pbin}
\ee
where $n_k$ is the number of matter power spectrum bins, and $D_+(z)$ is the growth factor. We normalize the growth factor to \(D_+(0)=1\), so that \(p_i\) denotes the matter-power-spectrum amplitude in the \(i\)th bin at \(z=0\):
\be
P(k,0)\simeq p_i
\ee
The weak lensing power spectrum $C_\ell$ is obtained through the Limber approximation projection.
\be
\tilde{C}^{ab}_\ell = \int\dfrac{\dd\chi}{\chi^2} \tilde{W}^a_\gamma(\chi)\tilde{W}^b_\gamma(\chi)P\left(k=\dfrac{\ell+1/2}{\chi};z(\chi)\right)
\label{Cell_original}
\ee
where $\chi$ is the radial comoving distance, and $\tilde{W}_\gamma^a(\chi)$ is the nulled lensing kernel computed by the source redshift distribution of the $a^{th}$ tomographic bin of a given survey. We refer the reader to \citet{Robertson26nulling} for a summary of different capable nulling methods and their corresponding lensing kernels. In this work, we will use the Bernardeau-Nishimichi-Taruya Transform \citep[][]{BNT,Gu25BNT1} \footnote{Note that nulling is not a compulsory element in this method.}. Introducing the compact notation $\mathbb{K}^{[a,b]}(\chi)\equiv \tilde{W}^a_{\gamma}(\chi)\tilde{W}^b_{\gamma}(\chi)/\chi^2$, and substituting Eq.\eqref{eq:Pbin} into Eq.(\ref{Cell_original}) gives
\be
\widetilde C^{ab}_{\ell_j}
\simeq
\int_0^{\chi_H}d\chi\,\mathbb K^{ab}(\chi)
D_+^2[z(\chi)]
\sum_{i=1}^{n_k}p_i
T_i\!\left(\frac{\ell_j+1/2}{\chi}\right)
\ee
Separating the spatial and temporal factors of the matter power spectrum and substituting the discretised power spectrum into the Limber integral yields a linear projection operator $\mathcal{L}^{j;[a,b]}_{i}$:
\be
\widetilde C^{ab}_{\ell_j}=
\sum_{i=1}^{n_k}
\underbrace{\left[
\int_0^{\chi_H}d\chi\,\mathbb K^{ab}(\chi)
D_+^2[z(\chi)]
T_i\!\left(\frac{\ell_j+1/2}{\chi}\right)
\right]}_{\mathcal{L}^{j;[a,b]}_{i}}
p_i
\label{eq:Ctildeablj}
\ee

Once the geometry and growth history are specified, this operator can be used for arbitrary band amplitudes. 
We introduce a compact data index \(\alpha=(j,a,b)\), in order to write $\mathcal{L}^{j;[a,b]}_{i}=\mathcal{L}_{\alpha i}$ and define:
\be
c_\alpha\equiv\sum_i\mathcal{L}_{\alpha i}p_i\implies
\bm c=\bm{\mathcal{L}}\bm p.
\ee


The next step is to solve for $\bm p$. For improved numerical stability, we adopt a fixed reference spectrum $\bm{p^0}$, representing a baseline estimate of the matter power spectrum, and reconstruct fractional deviations from it through a single linear-system solution.
The reconstructed spectrum $\bm{p}$ is given by:
\be \label{eqn:p0}
\bm{p} = (\mathbf{1}+\bm{r})\odot\bm{p^0},
\ee
where $\bm{1}$ is a vector of ones and $\bm{r}$ is the bin-wise deviation to apply to $\bm{p^0}$ to get the reconstructed spectrum. The $\odot$ sign denotes the Hadamard product such that $p_i = (1+r_i)\times p_i^0$.

We can now generalise the preceding derivation to include nonlinear evolution. Let \(P^0(k,z)\) denote the full nonlinear reference matter power spectrum, whose present-day band amplitudes are given by \(\mathbf p^0\). We assume that the fractional deviations \(r_i\) from this reference spectrum are independent of redshift, such that
\be
P(k,z)=P^0(k,z)
\left[1+\sum_{i=1}^{n_k}r_iT_i(k)\right].
\ee
This generalisation preserves the scale-dependent redshift evolution of the reference spectrum. The projection operator defined in Eq.\eqref{eq:Ctildeablj} is consequently modified through the substitution
\be
D_+^2(z)T_i(k)
\longrightarrow
\frac{P^0(k,z)}{p_i^0}T_i(k).
\ee
Since the reference spectrum is fixed, the projection remains linear in the unknown band amplitudes. Throughout the remainder of this work, \(\mathcal L\) denotes this generalised projection operator.

We construct the response through single-bin fractional perturbations of the reference spectrum. Let \(\mathbf c_{\rm obs}\) denote the measured shear band powers, arranged in the same angular and tomographic ordering as the rows of \(\mathcal L\). For a chosen reference matter power spectrum \(\mathbf p^0\), the corresponding predicted shear-data vector is \(\mathbf c^0=\mathcal L\mathbf p^0\). We define the observed residual
\be
\Delta\mathbf c\equiv\mathbf c_{\rm obs}-\mathbf c^0.
\ee
Within the adopted projection model, this residual reflects both departures of the underlying matter spectrum from the reference and measurement noise. Writing the unknown spectral correction as \(\Delta\mathbf p\equiv\mathbf p-\mathbf p^0\), or equivalently \(\Delta p_i=p_i^0r_i\), linearity of the projection gives
\be
\Delta\mathbf c
=\mathcal L\Delta\mathbf p+\boldsymbol\epsilon
=\mathcal L\,\operatorname{diag}(\mathbf p^0)\mathbf r
+\boldsymbol\epsilon,
\label{eq:Delta_c_long}
\ee
where \(\boldsymbol\epsilon\) is the measurement-noise vector, assumed to have zero mean and covariance \(\mathbf C\). Thus \(\Delta\mathbf c\) is known from the observations and reference prediction, while the fractional deviations \(r_i\) are the unknown quantities to be estimated. Because each shear band power receives contributions from multiple matter-power bins, these deviations must be inferred jointly. 
We therefore estimate the $n_k$ components of $\mathbf r$, treating $\boldsymbol\epsilon$ as a random noise vector with known covariance.

For each matter-power bin \(i\), we construct two predicted shear-data vectors, \(\mathbf c_i^+\) and \(\mathbf c_i^-\), by multiplying the nonlinear reference spectrum \(P^0(k,z)\) by \(1\pm\beta\) within that bin at every redshift. Here \(\beta>0\) is a fixed fractional perturbation, and all other band amplitudes and projection ingredients remain unchanged. By linearity,
\be
\ba
P_i^\pm(k,z) &= P^0(k,z)[1 \pm \beta T_i(k)] \\
\mathbf c_i^\pm
&= \mathbf{c}^0\pm\beta p_i^0\mathcal L_{:i},
\ea
\ee
where \(\mathbf c^0=\mathcal L\mathbf p^0\) is the reference prediction and \(\mathcal L_{:i}\) denotes the \(i\)th column of the projection matrix. We define the response to a unit fractional change in bin \(i\) as
\be
\mathbb L_{:i}
\equiv\frac{\mathbf c_i^+-\mathbf c_i^-}{2\beta}
=p_i^0\mathcal L_{:i}.
\ee%
Collecting these response vectors as columns gives
\be
\mathbb L=\mathcal L\,\operatorname{diag}(\mathbf p^0),
\label{eq:15}
\ee
Substituting Eq.\eqref{eq:15} into Eq.\eqref{eq:Delta_c_long} gives
\be
\Delta\mathbf c=\mathbb L\mathbf r+\boldsymbol\epsilon.
\label{eq:Delta_c}
\ee
We determine the \(r_i\) by finding which combination best explains the measured residual \(\Delta\mathbf c\), accounting for its uncertainties. For any proposed \(\mathbf r\), the predicted residual is \(\mathbb L\mathbf r\). Its difference from the measured residual is therefore
\be
\Delta\mathbf c-\mathbb L\mathbf r.
\ee
Assuming Gaussian measurement noise with covariance \(\mathbf C\), we quantify this mismatch using
\be
\chi^2(\mathbf r)=
(\Delta\mathbf c-\mathbb L\mathbf r)^T
\mathbf C^{-1}
(\Delta\mathbf c-\mathbb L\mathbf r).
\label{eq:chi2}
\ee



%
%


The unregularised fit is ill-conditioned. Without regularisation, we estimate the fractional corrections by minimising the data-misfit function \(\chi^2(\mathbf r)\) defined in Eq.(\ref{eq:chi2}). Denoting this estimate by \(\widetilde{\mathbf r}_{\rm unreg}\), setting the derivatives with respect to the components of \(\mathbf r\) to zero gives
\be
\left(\mathbb L^T\mathbf C^{-1}\mathbb L\right)
\widetilde{\mathbf r}_{\rm unreg}
=
\mathbb L^T\mathbf C^{-1}\Delta\mathbf c.
\label{eq:unreg}
\ee
All matrices and the vector on the right-hand side are known, so the corrections are obtained by solving a linear system. However, this system is ill-conditioned: different combinations of matter-power amplitudes can produce similar projected shear signals, allowing measurement noise to generate large, oscillating corrections.

To reduce this instability, we introduce a preference for smoothly varying fractional band-power corrections. Since the bins are uniformly spaced in \(\ln k\), we quantify changes in the local slope of the fractional corrections through their second differences,
\[
S(\mathbf r)=\sum_{i=1}^{n_k}
(r_{i+1}-2r_i+r_{i-1})^2.
\]
This prescription allows the fractional corrections to vary linearly with \(\ln k\) in the interior bins while penalising rapid changes in their slope. We adopt the boundary convention \(r_0=r_{n_k+1}=0\), which introduces an additional preference for the reconstructed spectrum to approach the reference spectrum near the boundaries.
For the matrix formulation, we define the
$n_k\times n_k$ second-difference matrix
$\mathbf D_2$ by
\be
(\mathbf D_2\mathbf r)_i
=
r_{i+1}-2r_i+r_{i-1},
\ee
where the same smoothness measure can therefore be written as
\be
S(\mathbf r)
=
\|\mathbf D_2\mathbf r\|^2
=
\mathbf r^{\rm T}
\mathbf D_2^{\rm T}\mathbf D_2
\mathbf r.
\ee
For the fixed linear response and Gaussian covariance adopted here, the matrix appearing in Eq.(\ref{eq:unreg}) is also the Fisher information matrix for the fractional corrections:
\be
\mathcal F\equiv
\mathbb L^T\mathbf C^{-1}\mathbb L.
\ee
We use its average diagonal element, \(\operatorname{tr}(\mathcal F)/n_k\), to normalise the smoothness penalty relative to the curvature of the data-misfit function. The regularised reconstruction minimises the combined objective
\be
Q(\mathbf r)=
\chi^2(\mathbf r)
+
\lambda\frac{\operatorname{tr}(\mathcal F)}{n_k}
S(\mathbf r).
\ee
Here \(\lambda\geq0\) is a chosen regularisation strength, held fixed during the reconstruction. Setting \(\lambda=0\) recovers the unregularised fit; increasing \(\lambda\) places greater weight on smoothness relative to agreement with the data.

Because both terms in \(Q\) are quadratic in \(\mathbf r\), its minimum is again determined by a linear system. Differentiating the penalty contributes a term proportional to \(\mathbf D_2^T\mathbf D_2\mathbf r\). We therefore define the regularised normal matrix
\be
\widetilde{\mathcal F}_\lambda\equiv
\mathcal F+
\lambda\frac{\operatorname{tr}(\mathcal F)}{n_k}
\mathbf D_2^T\mathbf D_2. \label{eqn:reg_fisher}
\ee
Setting the gradient of \(Q\) to zero gives
\be
\widetilde{\mathcal F}_\lambda\,\widetilde{\mathbf r}
=
\mathbb L^T\mathbf C^{-1}\Delta\mathbf c. \label{eqn:regularised_likelihood}
\ee
Provided \(\widetilde{\mathcal F}_\lambda\) is nonsingular, the unique regularised estimate is
\be
\widetilde{\mathbf r}
=
\widetilde{\mathcal F}_\lambda^{-1}
\mathbb L^T\mathbf C^{-1}\Delta\mathbf c.
\label{eq:rest}
\ee
Substituting Eq.\eqref{eq:Delta_c} into Eq.\eqref{eq:rest} and averaging over zero-mean measurement noise at fixed response, covariance and regularisation strength gives
\[
\left\langle\widetilde{\mathbf r}\right\rangle
=\mathbf R_\lambda\mathbf r,
\]
where \(\mathbf R_\lambda\) is the resolution matrix defined in Eq.\eqref{eqn:Resolution_Matrix}. We can also directly assess how well such a proposed profile describes the observed shear data, independently of the regularisation procedure. For the Gaussian data likelihood, ${\mathscr L}({\mathbf r})\propto\exp[-\chi^2({\mathbf r})/2]$, expanding Eq.\eqref{eq:chi2} gives the likelihood ratio between the proposed and reference spectra,

\be
-2\ln\frac{\mathscr L(\mathbf r)}{\mathscr L(\mathbf 0)}
=\mathbf r^T\mathcal F\mathbf r-2\mathbf r^T\mathbf q,
\ee
where, using Eq.\eqref{eqn:regularised_likelihood}, we define
\be
\mathbf q=\mathbb L^T\mathbf C^{-1}\Delta\mathbf c=\widetilde{\mathcal F}_\lambda\widetilde{\mathbf r}
.
\ee
Although the reconstructed profile \(\widetilde{\mathbf r}\) depends on the regularisation strength \(\lambda\), the vector \(\mathbf q\) and hence the likelihood ratio are independent of it. Evaluating this ratio requires no inversion of \(\mathcal F\), even when individual bands are degenerate. For a suppression profile $\mathbf r=-a\mathbf u$ of fixed shape $\mathbf u$, the two numbers $\mathbf u^T\mathcal F\mathbf u$ and $\mathbf u^T\mathbf q$ determine the likelihood ratio at every amplitude $a$.

Applying the estimated fractional corrections from Eq.(\ref{eq:rest}) to the reference spectrum gives the reconstructed matter-power amplitudes,
\be
\widetilde{\mathbf p}
=(\mathbf1+\widetilde{\mathbf r})\odot\mathbf p^0.\label{eqn:reconstruction_amplitude}
\ee
For the observed data and fixed modelling choices, this defines a single reconstructed spectrum. We next estimate how measurement noise propagates into its uncertainties.

To propagate the adopted shear-data covariance \(\mathbf C\), we generate \(N_s\) Gaussian pseudo-realisations centred on the observed data vector:
\be
\mathbf c^{(s)}
=\mathbf c_{\rm obs}+\boldsymbol\epsilon^{(s)},
\qquad
\boldsymbol\epsilon^{(s)}
\overset{\rm iid}{\sim}\mathcal N(\mathbf0,\mathbf C),
\quad s=1,\ldots,N_s.
\label{eq:cs}
\ee
Here \(s\) labels the pseudo-realisation. Different realisations are independent, while the angular and tomographic components within each realisation retain the correlations specified by \(\mathbf C\). These pseudo-data provide a means of propagating the assumed measurement covariance; they are not additional observations.

For each pseudo-realisation, we calculate its residual relative to the same reference prediction,
\be
\Delta\mathbf c^{(s)}=\mathbf c^{(s)}-\mathbf c^0,
\label{eq:cdiff}
\ee
and apply the same reconstruction:
\be
\widetilde{\mathbf r}^{(s)}
=\widetilde{\mathcal F}_\lambda^{-1}
\mathbb L^T\mathbf C^{-1}\Delta\mathbf c^{(s)},
\qquad
\widetilde{\mathbf p}^{(s)}
=(\mathbf1+\widetilde{\mathbf r}^{(s)})\odot\mathbf p^0.
\label{eq:r_and_p_recon}
\ee
Once the projection operator is available, computing the reference spectrum accounts for most of the reconstruction time. We compute it once for the entire ensemble. We then use vectorised operations like \textsc{NumPy} to apply the same linear map to all $N_s$ Gaussian realisations at once. Increasing $N_s$ therefore adds little to the total runtime for the ensemble sizes used here. In this work, we use $N_s = 6301$.

The resulting ensemble \(\{\widetilde{\mathbf p}^{(s)}\}_{s=1}^{N_s}\) describes the variation induced by the adopted measurement covariance. For each \(k\)-bin, we report the ensemble median and the 16th and 84th percentiles as the central value and uncertainty limits. Under the fixed linear model, the population median coincides with the direct reconstruction in Eq.\eqref{eqn:reconstruction_amplitude}; a finite ensemble introduces Monte Carlo fluctuations.

These intervals quantify measurement-noise propagation through the regularised estimator. They are not posterior intervals and do not include regularisation bias or uncertainty in the fixed modelling inputs.

\paragraph*{Validation}

\begin{figure}
\centering
\includegraphics[width=0.47\textwidth, trim = 0.0cm 0.2cm 0.1cm 0.0cm, clip]{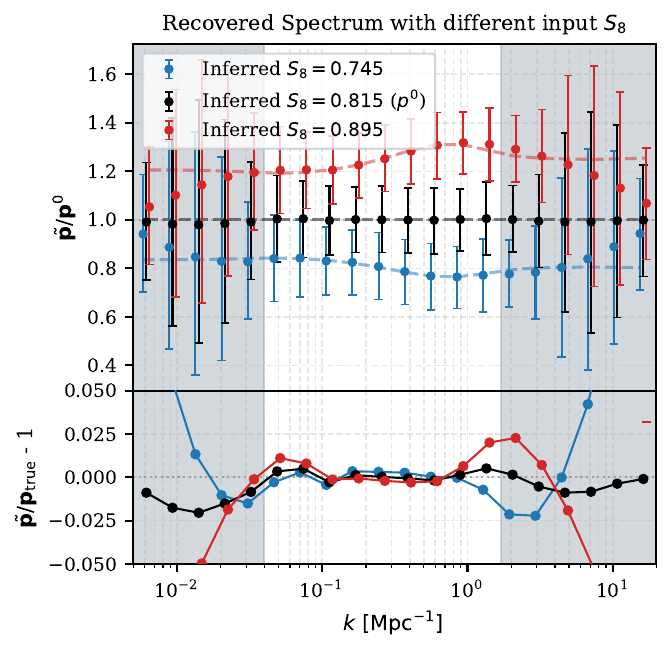}
\caption{
Reconstruction from noiseless synthetic shear spectra for three input values of \(S_8\), obtained by varying \(A_s\) while holding all other cosmological parameters fixed. All reconstructions use a common reference spectrum \(\mathbf p^0\) with \(S_8=0.815\) and second-order regularisation with \(\lambda=0.1\). Upper panel: reconstructed median amplitudes \(\widetilde{\mathbf{p}}/\mathbf{p}^0\) (symbols) and corresponding known input spectra \(\mathbf p_{\rm true}/\mathbf p^0\) (dashed curves). Colours identify the input models. Lower panel: fractional recovery residuals, \(\widetilde{\mathbf p}/\mathbf p_{\rm true}-1\); connecting lines guide the eye. Error bars show the 16th–84th percentile intervals obtained from separate Gaussian covariance-propagation realisations using the adopted KiDS pseudo-\(C_\ell\) covariance. They represent measurement-noise sensitivity, although the central input vectors are noiseless. Most uncertainty bars extend beyond the lower panel’s displayed range.
} 
\label{fig:S8_test}
\end{figure}

We test the reconstruction using noiseless theoretical shear spectra generated from three input matter power spectra with \(S_8=0.745\), \(0.815\), and \(0.895\). We obtain these models by varying the primordial amplitude \(A_s\), while holding all other cosmological parameters, including \(\Omega_m\), fixed. All three reconstructions use a common reference spectrum \(\mathbf p^0\) with \(S_8=0.815\) and second-order regularisation with \(\lambda=0.1\). For covariance weighting and uncertainty propagation, we adopt the KiDS pseudo-\(C_\ell\) covariance whose Gaussian component is evaluated using theoretical shear spectra.

Figure 1 distinguishes changes in the input spectrum from errors in recovering it. The upper panel compares the reconstructed amplitudes \(\widetilde{\mathbf p}/\mathbf p^0\) with the corresponding known inputs \(\mathbf p_{\rm true}/\mathbf p^0\), using the same reference denominator throughout. The departures from unity primarily reflect the deliberately imposed changes in clustering amplitude. Agreement between each reconstruction and its matching dashed input curve indicates successful recovery. The lower panel shows the fractional recovery residual, \(\widetilde{\mathbf p}/\mathbf p_{\rm true}-\mathbf 1\), directly comparing each reconstruction with its own input.

No measurement-noise realisation is added to the input shear vectors. The error bars are calculated separately by propagating the adopted covariance through Gaussian pseudo-realisations centred on those noiseless vectors, following Eqs.(\ref{eq:cs})-(\ref{eq:r_and_p_recon}). The symbols show the reconstructed ensemble medians, and the error bars span the 16th–84th percentiles. These intervals describe measurement-noise sensitivity and are distinct from the central recovery residuals. Consequently, broad uncertainties at low \(k\) can coexist with central values close to the known inputs.

In the three amplitude tests, the fractional residuals of the central reconstructions stay below $2.5\%$ in absolute value over $0.04 < k < 1.7~\mathrm{Mpc}^{-1}$ (Figure~\ref{fig:S8_test}). We then hold $S_8$ fixed at 0.815 and change the nonlinear prescription used to generate the synthetic shear spectra. With the dark-matter-only (DMO) \textsc{HMcode}-2016 as the reference, the reconstruction recovers the scale-dependent suppression of power in the \textsc{HMcode}-2020 input (Figure~\ref{fig:NL_test}).
Appendix~\ref{app:regularisation} examines regularisation dependence, Appendix~\ref{app:projection} tests projection and nonlinear-model mismatches, and Appendix~\ref{app:ia} examines intrinsic alignment.


 

\paragraph*{Application to KiDS-Legacy}
We apply the reconstruction to galaxy-shape measurements from KiDS DR5 \cite{Wright24KiDSDR5}. Following \citet{Gu26BNT3}, we measure tomographic shear band powers with the pseudo-$C_\ell$ estimator implemented in \texttt{NaMaster} \cite{Alonso19Namaster}, accounting for survey masking and weighting. For the covariance comparison, we fix the tidal-alignment amplitude to $A_\mathrm{TA}=0$, motivated by the KiDS-Legacy nonlinear alignment (NLA) constraints, which are consistent with zero \cite{Wright25KiDSLegacy}. The treatment of nonzero intrinsic alignment is discussed in Appendix~\ref{app:ia}, where we recommend adopting independently constrained IA posteriors as priors for future applications of this reconstruction method.

\begin{figure}[htbp]
\centering
\includegraphics[width=0.47\textwidth, trim = 0.0cm 0.2cm 0.1cm 0.0cm, clip]{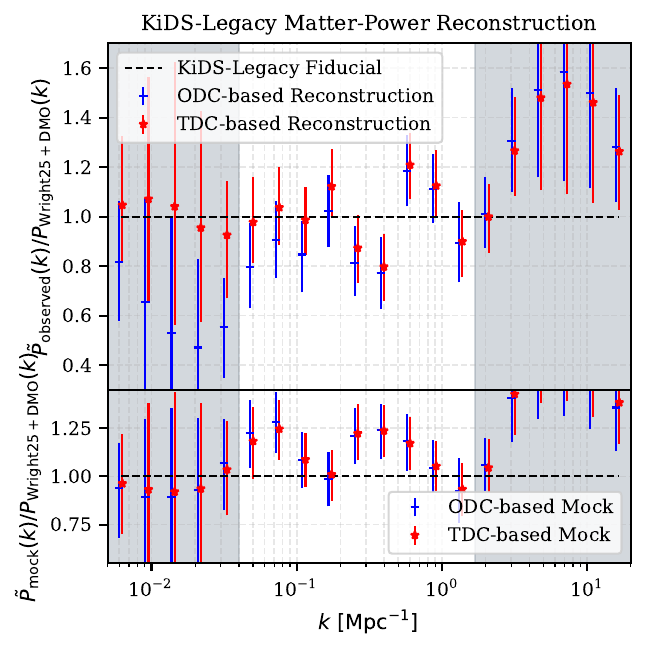}
\caption{Upper panel: The recovered $\tilde{P}(k)$ with the ODC and TDC setups from our KiDS-Legacy BNT paper \citep[][]{Gu26BNT3}. The real pseudo-$C_\ell$ data vector is used in this reconstruction, compared with the reference spectrum calculated from the KiDS-Legacy fiducial COSEBIs $S_8 = 0.815$ with $\Omega_c h^2= 0.153$, with a dark-matter-only \textsc{HMcode-2016} \citep[][]{Mead16HMcode} nonlinear spectrum.
Lower panel: Reconstruction of a noise-added mock data vector using the same ODC and TDC covariance matrices as in the upper panel. In particular, the ODC is constructed from the observed KiDS-Legacy spectra, not from the mock data vector.
For both panels, shaded regions indicate scales outside the validated range $0.04 < k < 1.7\ \mathrm{Mpc}^{-1}$. Both reconstructions use the same mock generated at the reference cosmology with a common Gaussian noise realisation drawn using the TDC. In both panels, symbols and error bars indicate the median and 16th–84th percentile range, respectively, and normalised by the same DMO reference spectrum.
} 
\label{fig:kids_covmat}
\end{figure}

We examine the sensitivity of the reconstructed spectrum to the Gaussian covariance prescription. We compare two prescriptions for the Gaussian covariance component: an observation-derived covariance (ODC), evaluated using the measured shear spectra, and a theory-derived covariance (TDC), evaluated using fixed theoretical spectra. Both covariance prescriptions are applied to the same observed shear-data vector. Consequently, in the observational reconstruction, the ODC weights are statistically coupled to the measured data vector, unlike the fixed TDC weights. The measured data vector, reference model, and the dimensionless regularisation strength are held fixed between the two reconstructions.

The largest differences between the reconstructions occur at \(k<0.04\,\mathrm{Mpc}^{-1}\), where ODC gives substantially lower power than TDC. These bands lie outside the range validated for quantitative recovery, so we use them to diagnose sensitivity to the covariance prescription.
Interestingly, applying the same observation-derived ODC to the noise-added mock data vector does not reproduce this suppression, yielding a reconstruction consistent with the TDC-based result. The covariance-dependent separation therefore depends on the data vector to which the covariance weights are applied, rather than on the covariance matrices alone. This single mock illustrates the sensitivity of the reconstruction to the covariance prescription. Quantifying a systematic bias would require an ensemble of independent mock realisations in which the observation-derived covariance is recomputed from each corresponding mock data vector.

In addition, both reconstructions show a dip near \(k\simeq0.3\)–\(0.4\,\mathrm{Mpc}^{-1}\) (Figure~\ref{fig:kids_covmat}). The median band powers rise above the DMO reference near \(k\simeq0.6\)–\(0.9\,\mathrm{Mpc}^{-1}\) and fall below it again in the highest validated band. We do not see a sustained increase in suppression towards higher \(k\) over the validated range. The measurement uncertainties and the dependence of the absolute amplitude on the assumed cosmology (Appendix~\ref{app:projection}) limit the constraints we can place on baryonic feedback.


Interestingly, several recent analyses favour strong feedback. \citet{Siegel25XraykszPksuppression} infer a $10\pm2\%$ suppression at $k=1\,h\,\mathrm{Mpc}^{-1}$, from eROSITA and kinetic Sunyaev–Zel'dovich measurements. Using the same dataset, KiDS-Legacy, \citet{Broxterman25Reconstruction} find a mean suppression of $30\%$ over $k=3–20~h~\mathrm{Mpc}^{-1}$, although this is outside our method validation $k$-range. Both studies quote suppression relative to a dark-matter-only spectrum. Since our results still retain substantial uncertainties around $k \sim 1~\mathrm{Mpc}^{-1}$ and do not extend deep enough into the nonlinear regime, they are not in statistical tension with these previous studies.

The reconstruction exposes a substantial change in the inferred large-scale power arising from covariance weighting while the measured signal remains unchanged. It recovers the diagnostic conclusion of our full posterior analysis \cite{Gu26BNT3} in less than a second per reconstruction, once the response operator has been constructed.
This speed makes repeated comparisons of covariance and other analysis choices practical before computationally expensive posterior sampling.

\paragraph*{Conclusions}
The conditional matter-power-spectrum inference problem can be solved algebraically at fixed projection geometry and growth history. Regularised inversion enables accurate recovery of the smooth spectral variations tested here, while avoiding iterative posterior sampling. 
Once the response operator is constructed, each reconstruction, including measurement-covariance propagation, takes approximately $0.5$ CPU seconds. Synthetic-data tests recover substantial amplitude shifts with fractional residuals below $2.5\%$ for $0.04 ~\mathrm{Mpc}^{-1}<k <1.7~\mathrm{Mpc}^{-1}$. Despite the severe ill-conditioning of the original inverse problem, accurate reconstruction remains possible because regularisation suppresses unstable spectral modes while preserving the smooth cosmological variations tested here.

For the same observed KiDS-Legacy shear vector, the large-scale suppression seen with ODC is substantially reduced with TDC. The largest differences occur outside the range validated for quantitative recovery. Applying the same two covariance matrices to a common noisy mock gives similar reconstructions. Establishing a systematic bias would require independent mocks with the ODC recomputed for each realisation.
Within the validated range, neither reconstruction shows a sustained increase in suppression towards higher \(k\). The present uncertainties and the dependence of the recovered amplitude on the assumed cosmology limit the interpretation in terms of baryonic feedback.
The reconstruction identifies the scales that drive the covariance sensitivity seen in our earlier posterior analysis \cite{Gu26BNT3}. Once the response operator has been constructed, the calculation takes less than a second, making repeated tests of covariance and projection assumptions practical before a full cosmological analysis.




\begin{acknowledgments}
\paragraph*{Acknowledgements} All theoretical calculations are based on \textsc{pyccl} \cite{Pyccl} and we present our whole calculation code suite and plot-making scripts in \cite{bnt_repo}. OpenAI \textsc{ChatGPT}, Moonshot \textsc{Kimi}, and \textsc{Minimax} has been used as the language polisher and the coding assistant throughout the work. We are grateful to Gary Bernstein, S\'ebastien Fabbro, Gary Hinshaw, Jean-Paul Kneib, Will Percival, Robert Reischke, Douglas Scott, Pengjie Zhang, Shuren Zhou, and the whole German Centre for Cosmological Lensing (GCCL) for their constructive feedback during the construction of the entire structure for the study and the analysis. SG acknowledges support from the John I. Watters Research Fellowship (award No. 6701), the University of Victoria, and the Tsung-Dao Lee Fellowship. ZY is supported by JSPS KAKENHI Grant Number 23H00108 and JST FOREST Program Grant Number JPMJFR2137. LvW acknowledges support from the Natural Sciences and Engineering Research Council of Canada (NSERC) and the Canadian Institute for Advanced Research (CIFAR).
\end{acknowledgments}

\bibliography{bnt_pk}

\clearpage
\appendix

\refstepcounter{section}\label{app:regularisation}
\paragraph*{Appendix \thesection: Regularisation}

\begin{figure}[htbp]
\centering
\includegraphics[width=0.47\textwidth, trim = 0.0cm 0.2cm 0.1cm 0.0cm, clip]{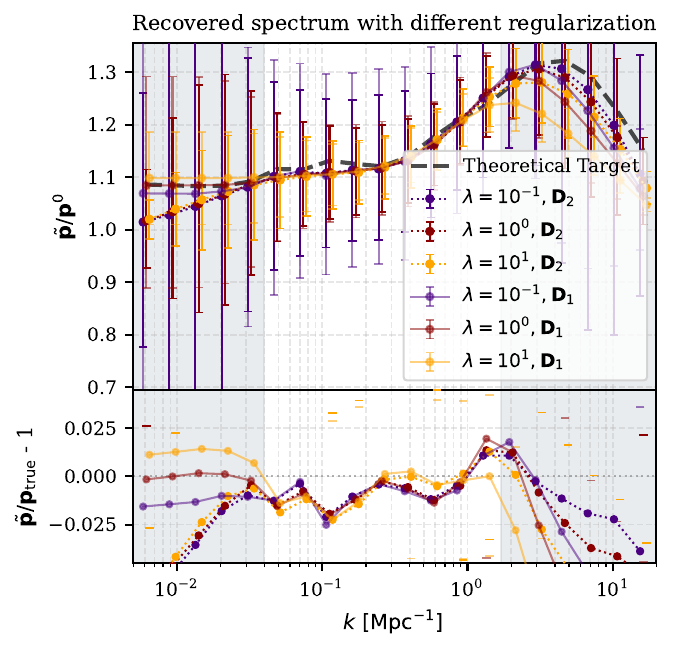}
\caption{
Dependence of the reconstruction on regularisation order and strength, using a target DMO spectrum with $S_8=0.850$ and a reference spectrum with baryonic feedback and $S_8=0.815$.
Upper panel: reconstructed and target spectra normalised by the reference spectrum.
Lower panel: fraction residuals between the reconstructed and target spectra. Reconstructions use either $\mathbf{D}_1$ or $\mathbf{D}_2$. Error bars show the $1\sigma$ range from propagation of the measurement covariance. For both panels, shaded regions indicate scales outside the validated range $0.04 < k < 1.7\ \mathrm{Mpc}^{-1}$.} \label{fig:artificial_test}
\end{figure}

Figure~\ref{fig:artificial_test} examines the dependence on regularisation order and strength using a synthetic shear vector generated with $S_8=0.850$ and a DMO nonlinear spectrum, compared to a reference spectrum with $S_8=0.815$ with baryonic feedback. We use second-order regularisation, which penalises local curvature in the multiplicative band amplitudes. Weak regularisation leaves large propagated uncertainties, particularly on large scales. As the regularisation strength increases, the choice of regularisation order becomes important for preserving genuine scale-dependent departures from the reference spectrum. For comparison, we consider the first-difference matrix $\mathbf D_1$, defined by
\be
(\mathbf D_1\mathbf r)_i=r_{i+1}-r_i,
\quad i=1,\ldots,n_k,
\label{eq:A1}
\ee
with $r_{n_k+1}=0$. First-order regularisation penalises variations between neighbouring multiplicative band amplitudes, whereas second-order regularisation allows linear trends in $\ln k$ to persist without penalty in the interior bins.
 
Although $\mathbf D_1$ yields smaller reconstruction residuals at $k<0.03~\mathrm{Mpc}^{-1}$ owing to the additional large-scale boundary condition imposed by $\mathbf D_2$, the latter more accurately recovers the scale dependence of the target spectrum on nonlinear scales.
Increasing $\lambda$ reduces noise amplification, but very strong regularisation, such as $\lambda=10$, suppresses scale-dependent departures from the reference spectrum and degrades the recovery of the target shape. Therefore, we adopt $\mathbf{D}_2$ regularisation throughout this work.

\begin{figure}[htbp]
\centering
\includegraphics[width=0.47\textwidth, trim = 0.0cm 0.2cm 0.1cm 0.0cm, clip]{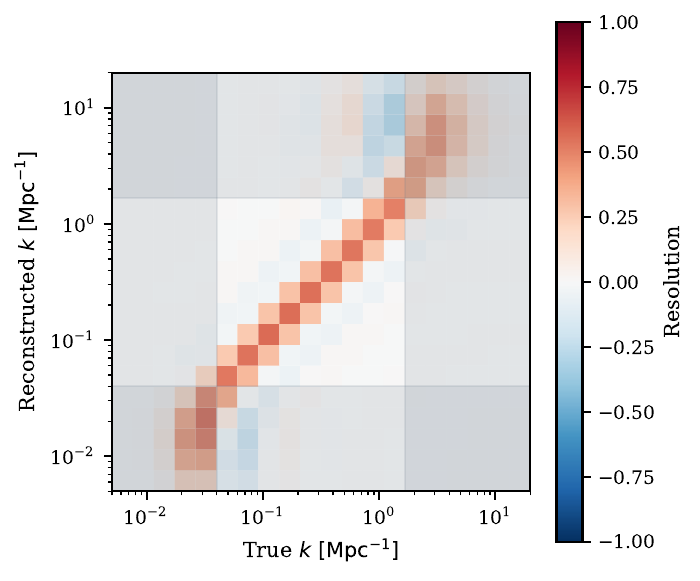}
\caption{
Resolution matrix $\mathbf{R}_\lambda$ for the
KiDS-Legacy reconstruction with second-order regularisation
and $\lambda=0.1$. Each column shows the mean reconstructed
fractional deviations in response to a unit fractional
perturbation in a single input band. Off-diagonal elements
quantify the leakage of power into neighbouring bands.
Shaded regions lie outside the validated range
$0.04<k<1.7~\mathrm{Mpc}^{-1}$.} \label{fig:resolution_matrix}
\end{figure}

The stability of the reconstruction can be understood through the resolution matrix,
\be
\mathbf{R}_\lambda=\left(\mathcal{F}+\lambda\frac{\mathrm{tr}(\mathcal{F})}{n_k}\mathbf{D}_2^T\mathbf{ D}_2\right)^{-1}\mathcal{F}. \label{eqn:Resolution_Matrix}
\ee
The trace of \(\mathbf R_\lambda\) quantifies the total number of effective spectral degrees of freedom. Its individual columns further reveal how a perturbation localised in one band propagates across the reconstructed spectrum (Figure~\ref{fig:resolution_matrix}). Despite the severe ill-conditioning of the unregularised Fisher matrix of the initial system, with a condition number of $3.6\times10^{8}$, even relatively weak regularisation substantially improves numerical stability. For $\lambda=0.1, 1,$ and $10$, the condition numbers decrease to $203$, $89$, and $205$, respectively, retaining approximately $7.0$, $5.0$, and $3.4$ effective spectral degrees of freedom out of twenty, as quantified by the trace of $\mathbf{R}_\lambda$. Numerical stability alone, however, does not determine which spectral bands remain resolved.

\begin{figure}[htbp]
\centering
\includegraphics[width=0.47\textwidth, trim = 0.0cm 0.2cm 0.1cm 0.0cm, clip]{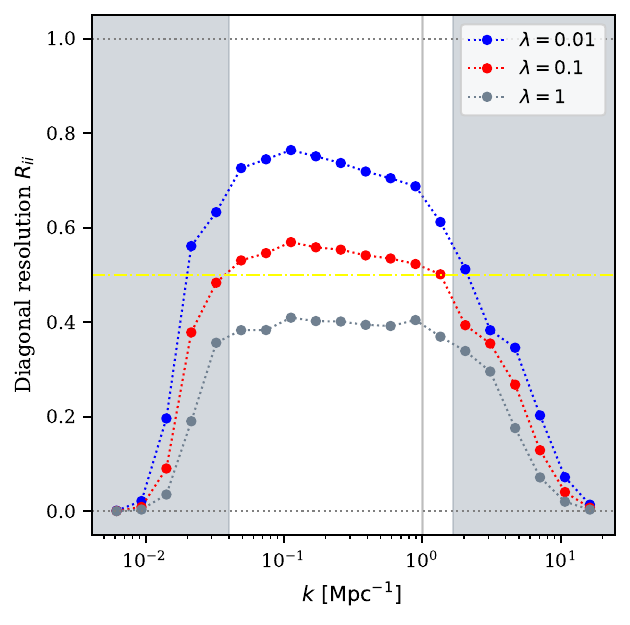}
\caption{Diagonal elements of the resolution matrix for
three regularisation strengths. Each point represents the
fraction of a localised perturbation recovered in its
original band. The horizontal dash-dotted yellow line marks our
resolution threshold, $R_{ii}=0.5$, and the vertical line
indicates $k=1~\mathrm{Mpc}^{-1}$. 
The shading part follows Figure~\ref{fig:resolution_matrix}. We select $\lambda=0.1$ as the largest tested value satisfying our resolution criterion in the band containing $k=1~\mathrm{Mpc}^{-1}$. We subsequently verify that this criterion is satisfied in every band across $0.04<k<1.7~\mathrm{Mpc}^{-1}$. Shading marks scales outside this interval.}
\label{fig:lambda_criteria}
\end{figure}

We consider a band resolved when the mean reconstruction of a localised perturbation is closer to the perturbed spectrum than to the reference spectrum. In terms of fractional band-power deviations, this requires
\be
\|\mathbf R_\lambda\mathbf e_i-\mathbf e_i\|_2^2
<\|\mathbf R_\lambda\mathbf e_i\|_2^2
\quad\Longleftrightarrow\quad
(\mathbf R_\lambda)_{ii}>\tfrac12.
\ee
Here, $\mathbf e_i$ denotes the $i$th unit vector in $k$-bin space, with components $(\mathbf e_i)_j=\delta_{ij}$. To minimise propagated statistical uncertainties, we select the largest $\lambda = 10^p,p\in\mathbb Z$ satisfying this criterion at our target scale, $k=1~\mathrm{Mpc}^{-1}$. For the band containing $k=1~\mathrm{Mpc}^{-1}$, the corresponding diagonal responses are approximately 0.69, 0.52 and 0.40 for $p = -2, -1, 0$, respectively (Figure~\ref{fig:lambda_criteria}). We therefore adopt $p = -1$, which corresponds to $\lambda=0.1$.
This resolution criterion quantifies the response to a perturbation localised in a single band. The reconstruction accuracy for smooth spectral variations can be substantially higher, since neighbouring bands contribute coherently to the recovered signal.

For the smooth input spectrum in Fig.~\ref{fig:artificial_test}, the absolute fractional reconstruction residuals with \(\mathbf D_2\) and \(\lambda=0.1\) remain below \(2.5\%\) for \(0.04<k<1.7\,\mathrm{Mpc}^{-1}\).
This level of accuracy is specific to the smooth spectral variation tested here and need not extend to sharp, localised spectral features. This demonstrates that accurate reconstruction of smooth cosmological spectral variations is possible despite the severe ill-conditioning of the original inverse problem.

\begin{figure}[htbp]
\centering
\includegraphics[width=0.47\textwidth, trim = 0.0cm 0.2cm 0.1cm 0.0cm, clip]{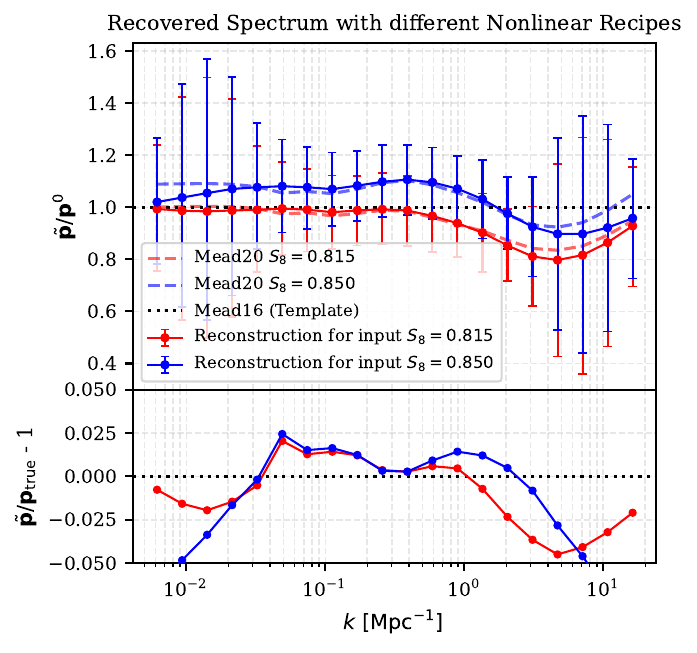}
\caption{Reconstruction of synthetic shear spectra generated with \textsc{HMcode-2020} at $S_8=0.815$ and $0.850$, using a \textsc{HMcode-2016} reference model with $S_8=0.815$.
Upper panel: target spectra (dashed curves) and reconstructed spectra (solid curves with error bars), normalised by the reference spectrum.
Lower panel: fractional residuals of the reconstructed spectra relative to their corresponding targets.
All reconstructions use $\mathbf{D}_2$ and $\lambda=0.1$. Error bars show the $1\sigma$ range from propagation of the measurement covariance.
} \label{fig:NL_test}
\end{figure}

\refstepcounter{section}\label{app:projection}
\paragraph*{Appendix \thesection: Sensitivity to projection and growth modelling}
We test the response to nonlinear-model mismatches by generating synthetic shear spectra with \textsc{HMcode-2020} \cite{Mead21HMcode}, for $S_8=0.815$ and $S_8=0.850$, and reconstructing them using the reference model based on \textsc{HMcode-2016} \cite{Mead16HMcode}. We test the response to nonlinear-model mismatches by generating synthetic shear spectra with \textsc{HMcode-2020} \cite{Mead21HMcode}, for $S_8=0.815$ and $S_8=0.850$, and reconstructing them using the reference model based on \textsc{HMcode-2016} \cite{Mead16HMcode}. For both \textsc{HMcode-2020} mocks, we fix the baryonic feedback parameter to $\log_{10}(T_{\rm AGN}/\mathrm{K})=7.8$. The dark-matter-only reference has $B = 3.13$ \citep[][]{Bullock01profile} and $S_8=0.815$.
The dark-matter-only reference has \(S_8=0.815\). The mock with \(S_8=0.815\) tests a change in the nonlinear prescription at fixed \(S_8\). The mock with \(S_8=0.850\) also tests a change in the clustering amplitude.
Figure~\ref{fig:NL_test} shows that the reconstruction captures the scale-dependent suppression relative to the reference prescription. 
For both inputs, the absolute fractional residuals of the central reconstructions, \(|\widetilde p_i/p_i^{\rm true}-1|\), remain below \(2.5\%\) in all bins with \(0.04<k<1.7\,\mathrm{Mpc}^{-1}\). The residuals grow on smaller scales. These tests show that the reconstruction can recover the spectral differences between the two nonlinear prescriptions. Constraining the strength of baryonic feedback from the data also requires accounting for measurement uncertainties and the dependence on the assumed cosmology.

\begin{figure}[htbp]
\centering
\includegraphics[width=0.47\textwidth, trim = 0.0cm 0.2cm 0.1cm 0.0cm, clip]{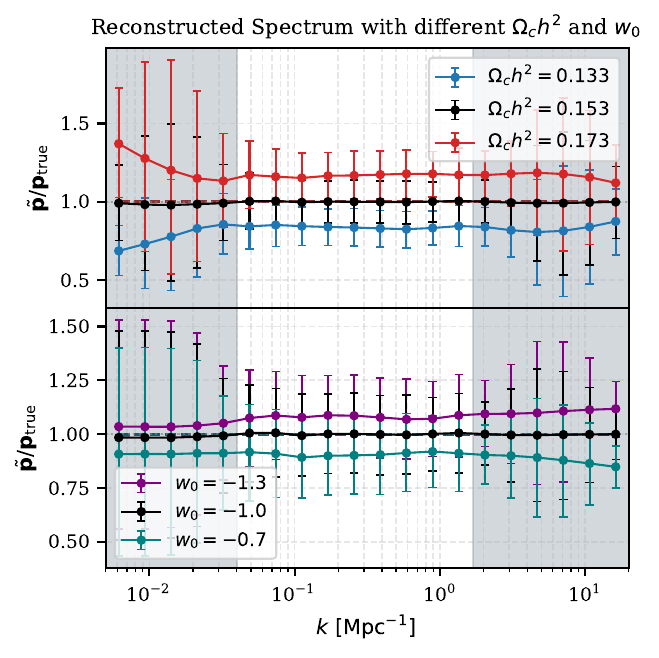}
\caption{Response to changes in the mock cosmology, with the reconstruction operator and reference spectrum held fixed at $\Omega_ch^2=0.153$ and $w_0=-1$.
Upper panel: variations in $\Omega_ch^2$.
Lower panel: variations in $w_0$.
All reconstructed spectra are normalised by the corresponding true input spectrum. For both panels, shaded regions indicate scales outside the validated range $0.04 < k < 1.7\ \mathrm{Mpc}^{-1}$.
} \label{fig:Growth_test}
\end{figure}

We next vary the cosmology used to generate the synthetic shear spectra while holding the reconstruction operator and reference spectrum fixed at $\Omega_ch^2=0.153$ and $w_0=-1$.Here we vary $\Omega_c h^2$ and $w_0$ one at a time, adjusting $A_s$ to maintain a fixed $S_8=0.815$ while keeping all other independent cosmological parameters unchanged.
Fig.~\ref{fig:Growth_test} shows the ratio of each reconstructed spectrum to its own input spectrum. When \(\Omega_ch^2\) is varied by \(\pm0.02\), the ratio differs from unity by more than \(30\%\) in the lowest \(k\) bin, which lies outside the validated interval. Within \(0.04<k<1.7\,\mathrm{Mpc}^{-1}\), the departures from unity are approximately \(15\)–\(18\%\) for these variations in \(\Omega_ch^2\) and of order \(10\%\) for changes of \(\pm0.3\) in \(w_0\).
These ratios describe the response to changes in both the underlying matter spectrum and the projection kernel. In the present implementation, the background geometry and growth history are specified externally when constructing the reconstruction operator. For the cosmological variations considered here, the resulting change in the reconstructed amplitude is approximately uniform across our targeted wavenumber range. Consequently, these variations have little impact on the local logarithmic slope of the reconstructed spectrum around \(k=1\,\mathrm{Mpc}^{-1}\). Our finding of no sustained increase in power suppression towards smaller scales is therefore relatively insensitive to the cosmological variations tested here, although the absolute amplitude of the suppression relative to the DMO reference remains sensitive to the assumed cosmology.

\begin{figure}[htbp]
\centering
\includegraphics[width=0.47\textwidth, trim = 0.0cm 0.2cm 0.1cm 0.0cm, clip]{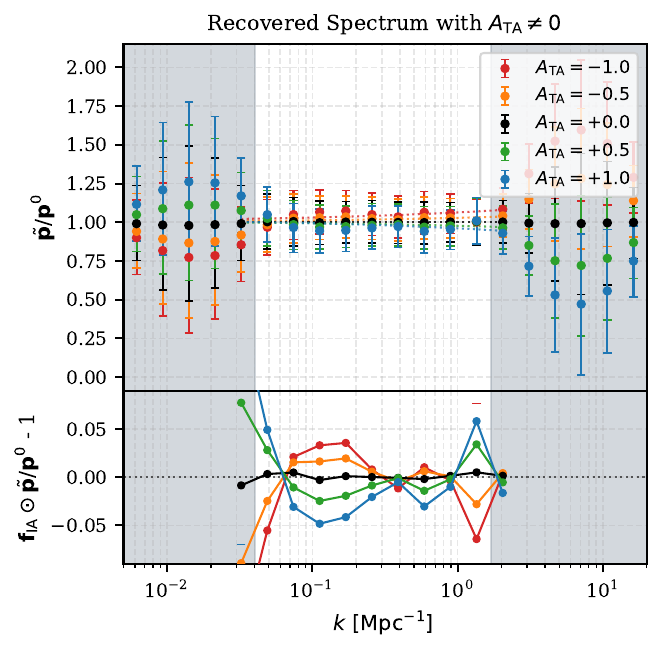}
\caption{Response of the reconstructed matter power spectrum to intrinsic alignment in the KiDS-Legacy mock setup. The input matter spectrum and the IA-free reconstruction operator are held fixed while $A_\mathrm{TA}$ is varied.
Upper panel: reconstructed spectra normalised by the input spectrum; dotted curves show the fitted response $f_\mathrm{IA}^{-1}$.
Lower panel: fractional residuals, $\mathbf f_\mathrm{IA}\odot\widetilde{\mathbf p}/\mathbf p^0 - \mathbf 1$, over the calibration range $0.03~\mathrm{Mpc}^{-1}<k<2.2~\mathrm{Mpc}^{-1}$.
Error bars show the $1\sigma$ percentile range from propagation of the measurement covariance. Shaded regions indicate scales outside the validated range $0.04 < k < 1.7\ \mathrm{Mpc}^{-1}$.
} \label{fig:ia_test}
\end{figure}

\refstepcounter{section}\label{app:ia}
\paragraph*{Appendix \thesection: Intrinsic-alignment calibration}
Figure~\ref{fig:ia_test} quantifies the response of the reconstruction to intrinsic alignment (IA) by varying the tidal-alignment amplitude $A_\mathrm{TA}$ while holding the input matter power spectrum $\mathbf p^0$ and the IA-free reconstruction operator fixed. Within the nonlinear alignment (NLA) model, intrinsic galaxy shear responds linearly to the tidal field with amplitude $A_\mathrm{TA}$. Because two-point correlation, line-of-sight projection, BNT transformation, and band-power windowing are all linear operations on the three-dimensional power spectra, the noiseless shear data vector at fixed cosmology decomposes exactly into shear-shear ($\mathrm{GG}$), shear-shape ($\mathrm{GI}+\mathrm{IG}$), and shape-shape ($\mathrm{II}$) terms,
\be
\mathbf c(A_\mathrm{TA}) = \mathbf c^0 + A_\mathrm{TA}\mathbf c^{\rm GI} + A_\mathrm{TA}^2\mathbf c^{\rm II}.
\ee
Propagating $\mathbf c_{\rm obs} = \mathbf c(A_\mathrm{TA}) + \boldsymbol\epsilon$ through the linear estimator in Eq.(\ref{eq:rest}) with fixed IA-free operator $\mathbb K_\lambda \equiv \widetilde{\mathcal F}_\lambda^{-1}\mathbb L^T\mathbf C^{-1}$ and averaging over zero-mean measurement noise $\boldsymbol\epsilon$ yields an exact quadratic response in each $k$-bin,
\be
\ba
\langle\widetilde{\mathbf r}(A_\mathrm{TA})\rangle &= A_\mathrm{TA}\mathbf g + A_\mathrm{TA}^2\mathbf h, \\
\mathbf g &\equiv \mathbb K_\lambda\mathbf c^{\rm GI}, \qquad \mathbf h \equiv \mathbb K_\lambda\mathbf c^{\rm II}.
\ea
\ee
Since $\langle\widetilde p_i(A_\mathrm{TA})\rangle = (1 + A_\mathrm{TA} g_i + A_\mathrm{TA}^2 h_i)p_i^0$, recovering the uncontaminated spectrum requires a multiplicative correction $\mathbf p_{\rm true} \simeq \mathbf f_\mathrm{IA}(A_\mathrm{TA})\odot\widetilde{\mathbf p}(A_\mathrm{TA})$ whose exact mean-field form in bin $i$ is $(1 + A_\mathrm{TA} g_i + A_\mathrm{TA}^2 h_i)^{-1}$.

Over the IA-calibrated range $0.03~\mathrm{Mpc}^{-1}<k<2.2~\mathrm{Mpc}^{-1}$, the $\mathrm{II}$ projection carries a non-negative squared radial kernel that tracks the matter power spectrum shape, keeping $h_i$ small, positive, and weakly scale-dependent ($h(k) \simeq c_2$). By contrast, $\mathbf c^{\rm GI}$ couples the BNT-localised lensing kernel to the BNT-weighted source density distribution, whose redshift-evolving kernel ratio and alternating BNT weights induce a smooth scale drift across $k$. Capturing this mild scale dependence with a sub-linear $(k/k_\mathrm{p})^{1/3}$ expansion motivates the three-parameter transfer function
\be
\ba
f_\mathrm{IA}(k,A_\mathrm{TA};c_0,c_1,c_2)
= \Big\{ 1 &+ A_\mathrm{TA}\!\left[c_0 + c_1\!\left(\frac{k}{k_\mathrm{p}}\right)^{1/3}\right] \\
&+ c_2 A_\mathrm{TA}^2 \Big\}^{-1},
\ea
\label{eqn:F_IA}
\ee
with fixed pivot $k_\mathrm{p}=0.1~\mathrm{Mpc}^{-1}$ and $\mathbf f_\mathrm{IA}$ denoting its evaluation at the $k$-bin centres. Because $\mathbf g$ and $\mathbf h$ depend explicitly on $\mathbb K_\lambda$, the compressed coefficients $(c_0, c_1, c_2)$ naturally encode the survey geometry, covariance $\mathbf C$, and regularisation choice. Calibrating Eq.(\ref{eqn:F_IA}) across $A_\mathrm{TA}$ for the KiDS-Legacy setup ($\mathbf{D}_2$ and $\lambda=0.1$) gives $(c_0,c_1,c_2)=(0.010,-0.028,0.012)$, reproducing the IA-induced response with percent-level residuals over the calibrated range. Once calibrated, Eq.(\ref{eqn:F_IA}) allows independently constrained IA posteriors—for example from galaxy--galaxy lensing or joint $3\times2\mathrm{pt}$ analyses—to be incorporated directly as priors in future reconstructions at negligible computational cost.

\end{document}